\pdfoutput=1
\documentclass[conference]{IEEEtran}
\usepackage[T1]{fontenc}
\usepackage[utf8]{inputenc}
\usepackage{cite,amsmath,amssymb,graphicx,booktabs,url}
\usepackage[hidelinks]{hyperref}
\hypersetup{
  pdftitle={TitleBridge: Recovering Missing Documents for Two-Hop Retrieval with Title Mentions},
  pdfauthor={Xiao Yue}
}
\newcommand{\sys}{\textsc{TitleBridge}}
\begin{document}
\title{TitleBridge: Recovering Missing Documents for\\ Two-Hop Retrieval with Title Mentions}
\author{\IEEEauthorblockN{Xiao Yue}
\IEEEauthorblockA{Oakland University\\
Email: xiaoyue@oakland.edu}}
\maketitle

\begin{abstract}
A retrieved passage often names a second document that never appears in the question. In collections with canonical page titles, exact title mentions can recover that missing evidence without extra training, generative models, named entity recognizers, or graph propagation. TitleBridge scans the top three results of a hybrid retriever for complete page titles, reranks candidates using bidirectional mentions, and reserves up to two of the ten output slots for linked pages.
Across 2,363 multi-document MuSiQue questions, TitleBridge improves complete document retrieval at ten over an in-pool title reranker by 5.80 percentage points (95\% group bootstrap interval $[3.86,8.07]$), while complete supporting-paragraph coverage rises from 17.22\% to 23.15\%. Gains concentrate on the 1,199 two-hop questions, where full document coverage rises from 39.95\% for the hybrid retriever to 53.21\%, with little effect at three or four hops. On 492 held-out HotpotQA questions, complete document retrieval improves from 86.38\% for the in-pool reranker to 92.68\%. At ten results on MuSiQue, overall document coverage is comparable to lexical query expansion and a title-anchored graph walk; TitleBridge takes 2.63\,ms of median post-processing versus 134.14\,ms for the walk, while the walk retrieves more complete two-hop sets when only five results are returned.
\end{abstract}


\section{Introduction}
Multi-hop question answering requires combining evidence across multiple documents~\cite{hotpot,musique}. Standard lexical, dense, and hybrid retrievers score passages against the question alone. When a supporting page connects only through an entity named in another passage, single-pass search often misses it.

Consider a question asking who designed a museum in a particular town. The town's page may give the museum's full name, while only the museum's page identifies the architect. Searching with the original question can retrieve the town yet omit the museum from the candidate pool, or rank it too low for a reader to see.

Finding a missing page and admitting it into the top-$k$ results are separate problems. On our MuSiQue collection, a hybrid retriever puts all supporting titles in its candidate pool for 45.70\% of multi-document questions, and exact title lookup raises pool coverage to 54.38\%. Reranking by title mentions alone, however, converts none of those added pages into top-ten full hits because newly retrieved pages enter far down the list.

\begin{figure}[t]
\centering
\includegraphics[width=0.95\columnwidth]{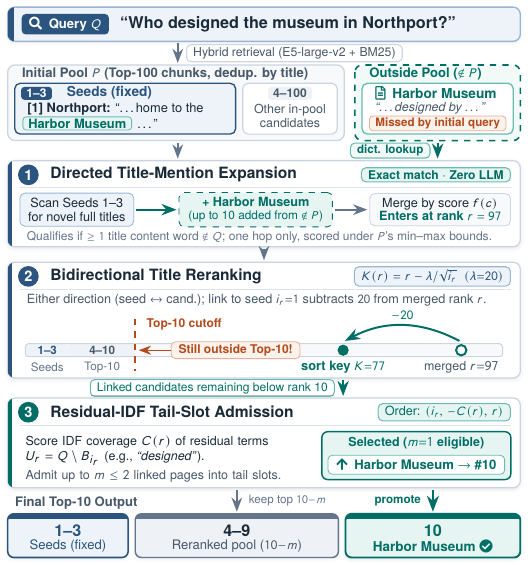}
\caption{An illustrative query in which a page named by the first result enters at rank 97. Because its reranker sort key of 77 leaves it outside the top ten and only one eligible page remains, the final step replaces only rank 10.}
\label{fig:example}
\end{figure}

Prior multi-hop retrievers bridge missing evidence by learning follow-up queries from context (GoldEn Retriever~\cite{qi}), conditioning a second dense search on retrieved text~\cite{mdr}, or traversing Wikipedia hyperlink graphs~\cite{asai}. We examine a simpler setting where canonical page titles can be matched directly by dictionary lookup, without hyperlink annotations or a second neural encoding pass. Exact matching cannot follow aliases or descriptive clues, so its reach is narrower, but it runs in a few milliseconds.

Concurrent work by Azad~\cite{azad} shows that anchoring entity mentions to page titles improves a personalized PageRank walk on Wikipedia benchmarks, while tested entity co-occurrence edges add little and the gains do not transfer to news. We compare a single local title lookup against a corpus-wide walk by adapting Azad's released implementation~\cite{package} to the same initial hybrid results and evaluating both at cutoffs of five and ten.

We introduce \sys{} (N1)\footnote{Code and results at \url{https://github.com/YxRicardo/TitleBridge}.}, a deterministic procedure combining directed title expansion, bidirectional title reranking, and reserved tail-slot admission (Fig.~\ref{fig:example}), and evaluate it on pooled HotpotQA and MuSiQue collections. Holding the title reranker fixed isolates the joint effect of expansion and tail-slot admission, while a lexical-expansion baseline tests how far the same three seed passages go without title lookup.

Because a retrieved page can contain several paragraphs while only one supports the answer, we trace each returned chunk to its annotated source and report complete coverage at both page and evidence levels. We also break results down by hop count and account for shared subquestions in MuSiQue when estimating confidence intervals.

\section{TitleBridge}
\subsection{Hybrid retrieval and document identity}
We search body text with E5-large-v2~\cite{e5} and BM25~\cite{bm25}. Let $P$ be the 100 chunks with the highest cosine scores $s_D$, and let $s_L$ be the BM25 score. For either score, $u_P(s)$ subtracts its minimum on $P$ and divides by its range on $P$, returning zero for a constant score. We rank $P$ by decreasing
\begin{equation}
f(c)=0.75\,u_P(s_D(c))+0.25\,u_P(s_L(c))
\end{equation}
and retain the first chunk per original title as its representative. We call this ranking \emph{Hybrid} and fix its first three documents as seeds throughout TitleBridge. Dense retrieval sets membership in $P$, and BM25 reorders chunks within $P$.

\subsection{One directed expansion}
For each seed, we scan its body text for contiguous sequences of normalized words that match a complete page title, including any parenthetical qualifier. A title qualifies only when at least one of its content words is absent from the question, so the lookup follows names introduced by the seed while ignoring names the question already supplies.

Each match retrieves every page with that normalized title outside the original pool. We represent each new page by its highest-scoring chunk under the same fusion function, using the score bounds of $P$. We keep up to ten additions, giving priority to mentions from earlier seeds and breaking ties by higher fusion score, then merge them with the non-seed candidates by score. Expansion stops after this single step, even when a new page names another page.

\subsection{Bidirectional title reranking}
For a candidate at merged rank $r>3$, let $I_r$ be the set of seed ranks $i$ where either the seed body mentions the candidate title or the candidate body mentions the seed title. The same eligibility rule applies to the mentioned title in either direction; reverse matches can promote an existing candidate, though they cannot discover an unseen page. Writing $i_r=\min I_r$ when $I_r$ is nonempty, we stably sort non-seeds by increasing key
\begin{equation}
K(r)=r-\lambda b_r,\quad
 b_r=\begin{cases}1/\sqrt{i_r}& I_r\ne\varnothing,\\
 0&\text{otherwise.}\end{cases}
\label{eq:key}
\end{equation}
With $\lambda=20$, even a mention linked to the first seed lowers a page's sort key by 20; because ties preserve earlier ranks, it moves a page up by at most 19 places, so no page at rank 30 or below can enter the top ten through this sort alone.

\subsection{Allocating the last two positions}
The final step considers linked candidates that remain outside the reranked top ten, including candidates already present in $P$. To prioritize pages that complement the seed, let $Q$ be the set of query content words and $B_j$ the set of body tokens at merged rank $j$. We score coverage of the residual query $U_r=Q\setminus B_{i_r}$ by
\begin{equation}
\begin{aligned}
 C(r)&=\frac{\sum_{t\in U_r\cap B_r}w(t)}{\sum_{t\in U_r}w(t)},\\
 w(t)&=\frac{\log((D+1)/(\mathrm{df}(t)+1))}{\log(D+1)} .
\end{aligned}
\end{equation}
Here $D$ counts documents and $\mathrm{df}(t)$ counts documents containing token $t$ in any body chunk; unseen words receive weight one, and a zero denominator gives $C(r)=0$.

We select up to two candidates in ascending lexicographic order of $(i_r,-C(r),r)$. When $m$ qualify after this cap, we keep the first $10-m$ reranked results and append the selected $m$ in order. This step modifies at most ranks 9 and 10 of the reranked list (while expansion and reranking operate from rank 4 onward). Queries with no linked candidates outside the top ten pass through unchanged.

\section{Evaluation protocol}
\subsection{Collections and separation of questions}
For each dataset, we pool contexts across questions into a shared corpus that includes distractors from other questions rather than indexing all of Wikipedia.

\paragraph{HotpotQA}
Pooling the 7,405 distractor development questions gives 66,581 titles and 73,585 chunks. We partition the questions into disjoint exploration (2,000), selection (H-dev, 2,369), and held-out (H-held, 492) splits; the remaining 2,544 questions were used in earlier reranker development and validation (2,486) or dropped for annotation, duplicate, or title errors (58).

\paragraph{MuSiQue}
We pool unique title-paragraph pairs from the answerable v1.0 training and development contexts into 101,962 paragraphs, 84,459 titles, and 108,251 chunks, using training contexts purely as background documents. We evaluate the method unchanged on the 2,417 development questions. Our primary set consists of the 2,363 multi-title questions (1,199 two-hop, 759 three-hop, and 405 four-hop); the appendix checks sensitivity when the 54 single-title questions are included.

\begin{table*}[t]
\caption{Document FH@10 (\%) and candidate completeness (\%) before and after title expansion. The primary difference is N1 minus A0 in percentage points (pp), with paired 95\% intervals over MuSiQue groups or HotpotQA questions. The final three rows partition MuSiQue. H-dev was used for selection.}
\label{tab:main}
\centering\footnotesize
\setlength{\tabcolsep}{2pt}
\begin{tabular*}{\textwidth}{@{\extracolsep{\fill}}lrrrrrrrrrrr@{}}
\toprule
Set & $n$ & Hybrid & A0 & A1 & N0 & E1 & L1 & \textbf{N1} & Pool A0$\to$N1 & $\Delta$ & 95\% CI\\
\midrule
H-dev & 2,369 & 81.93 & 86.58 & 88.05 & 86.79 & 88.22 & 88.43 & \textbf{91.35} & 92.28$\to$96.67 & $+4.77$ & $[+3.71,+5.87]$ \\
H-held & 492 & 80.69 & 86.38 & 90.04 & 86.38 & 90.04 & 90.24 & \textbf{92.68} & 93.29$\to$97.97 & $+6.30$ & $[+3.86,+8.94]$ \\
\midrule
MuSiQue & 2,363 & 27.13 & 28.44 & 29.24 & 28.44 & 29.24 & 29.45 & \textbf{34.24} & 45.70$\to$54.38 & $+5.80$ & $[+3.86,+8.07]$ \\
\midrule
2 hops & 1,199 & 39.95 & 41.95 & 43.62 & 41.95 & 43.62 & 43.95 & \textbf{53.21} & 58.38$\to$71.23 & $+11.26$ & $[+8.36,+14.27]$ \\
3 hops & 759 & 19.89 & 20.55 & 20.69 & 20.55 & 20.69 & 20.55 & \textbf{21.08} & 42.95$\to$47.96 & $+0.53$ & $[-2.43,+4.59]$ \\
4 hops & 405 & 2.72 & 3.21 & 2.72 & 3.21 & 2.72 & 3.21 & \textbf{2.72} & 13.33$\to$16.54 & $-0.49$ & $[-1.05,0.00]$ \\
\bottomrule
\end{tabular*}
\end{table*}
\subsection{Baselines and model selection}
Our primary comparison is N1 against A0 on MuSiQue. In the ablation family, A0 applies Eq.~\eqref{eq:key} to the initial pool $P$, A1 adds tail-slot admission to A0, N0 expands by title and reranks without tail slots, and N1 (TitleBridge) applies both. Two matched-budget controls, E1 and L1, replace title lookup with the next out-of-pool documents ranked by dense or positive BM25 score, matching N1's per-query expansion count while keeping the same representative rule, title reranker, and tail-slot step.

We chose $\lambda=20$ by five-fold cross-validation over $\{0,4,8,12,20\}$ on 400 HotpotQA development questions (all five folds picked 20) and selected the tail-slot rule on the HotpotQA exploration split. All parameters of N1 were fixed before evaluating on H-held or MuSiQue. The lexical query-expansion baseline was likewise tuned only on the HotpotQA exploration split before testing on H-held and MuSiQue.

\subsection{Metrics and uncertainty}
For a question with gold units $G$ and units $R_k$ covered by the first $k$ representatives, full hit is $\mathbf{1}[G\subseteq R_k]$ and recall is $|G\cap R_k|/|G|$, averaged across questions. Document full hit at ten (FH@10) is the primary metric; All@5 evaluates full hit at rank five of the same ranking, and pool completeness checks the unpruned candidate set. At the evidence level, MuSiQue requires a chunk from each supporting paragraph, while HotpotQA requires covering every non-whitespace character of each supporting sentence.

All confidence intervals are paired 95\% bootstrap intervals. On HotpotQA we resample individual questions. Because MuSiQue composes questions from shared subquestions, we cluster development questions connected by any shared subquestion (533 groups in the primary set) and resample whole groups with equal question weight.

\section{Results and mechanism}
\subsection{Recovery of missing pages}
On MuSiQue, TitleBridge increases document FH@10 from 28.44\% for the in-pool reranker (A0) to 34.24\% (Table~\ref{tab:main}). On held-out HotpotQA, all 31 net gains come from bridge questions; on comparison questions, where the query usually names both subjects, A0 and TitleBridge each recover both titles on 80 of 81 cases.

Splitting MuSiQue by whether the initial pool $P$ already holds all supporting pages shows that the net gain comes entirely from missing-page recovery. Among questions missing at least one page from $P$, title lookup completes the pool on 205 questions and TitleBridge recovers all supporting titles in the top ten on 143. When $P$ is already complete, TitleBridge gains 33 full hits and loses 39 relative to A0.

Pulling deeper candidates for the original query is much less effective. Adding the exact same number of out-of-pool pages per query via dense (E1) or lexical (L1) retrieval keeps pool completeness below 48\%, compared with 54.38\% for title lookup, and leaves both controls roughly five percentage points behind TitleBridge in FH@10 (Table~\ref{tab:secondary}).

\begin{table*}[t]
\caption{Complete coverage (All@5, FH@10) and macro recall (R) in percent. Evidence means MuSiQue source paragraphs or HotpotQA supporting sentences. Gap counts questions with all titles but incomplete evidence at ten. The two-hop subset belongs to MuSiQue.}
\label{tab:evidence}
\centering\footnotesize
\begin{tabular*}{\textwidth}{@{\extracolsep{\fill}}llrrrrrrrrr@{}}
\toprule
& &\multicolumn{4}{c}{Documents} & \multicolumn{4}{c}{Evidence} & \\
\cmidrule(lr){3-6}\cmidrule(lr){7-10}
Set & Method & All@5 & R@5 & FH@10 & R@10 & All@5 & R@5 & FH@10 & R@10 & Gap\\
\midrule
MuSiQue & Hybrid & 20.48 & 52.92 & 27.13 & 59.57 & 12.74 & 43.96 & 16.34 & 48.73 & 255 \\
 & A0 & 22.22 & 53.73 & 28.44 & 59.95 & 13.42 & 44.22 & 17.22 & 49.02 & 265 \\
 & \textbf{TitleBridge} & 22.22 & 53.74 & 34.24 & 62.94 & 13.42 & 44.24 & 23.15 & 51.90 & 262 \\
 & T10-2 & 20.48 & 52.92 & 29.92 & 61.20 & 12.74 & 43.96 & 18.92 & 50.64 & 260 \\
 & F20 & 23.57 & 55.25 & 32.54 & 62.87 & 14.64 & 45.45 & 20.44 & 51.50 & 286 \\
 & Walk-30 & 25.14 & 55.45 & 32.80 & 61.01 & 19.09 & 46.86 & 23.61 & 50.85 & 217 \\
\midrule
2 hops & Hybrid & 31.19 & 60.68 & 39.95 & 67.01 & 22.52 & 51.58 & 28.36 & 56.63 & 139 \\
 & A0 & 34.61 & 62.51 & 41.95 & 67.97 & 24.27 & 52.88 & 29.69 & 57.59 & 147 \\
 & \textbf{TitleBridge} & 34.61 & 62.51 & 53.21 & 73.23 & 24.27 & 52.88 & 40.70 & 62.59 & 150 \\
 & F20 & 35.36 & 63.34 & 46.96 & 70.64 & 25.52 & 53.34 & 34.61 & 59.88 & 148 \\
 & Walk-30 & 44.62 & 67.31 & 54.13 & 72.94 & 35.45 & 57.80 & 42.54 & 62.26 & 139 \\
\midrule
H-dev & Hybrid & 72.56 & 85.58 & 81.93 & 90.67 & 71.76 & 85.35 & 80.88 & 90.38 & 25 \\
 & A0 & 81.17 & 89.89 & 86.58 & 93.01 & 80.29 & 89.63 & 85.48 & 92.69 & 26 \\
 & \textbf{TitleBridge} & 81.30 & 89.95 & 91.35 & 95.34 & 80.41 & 89.69 & 90.29 & 94.89 & 25 \\
 & F20 & 76.95 & 87.82 & 87.04 & 93.41 & 76.07 & 87.53 & 85.94 & 93.03 & 26 \\
\midrule
H-held & Hybrid & 68.29 & 83.43 & 80.69 & 90.14 & 67.68 & 83.57 & 79.88 & 90.14 & 4 \\
 & A0 & 78.66 & 88.62 & 86.38 & 93.09 & 78.05 & 88.61 & 85.57 & 93.08 & 4 \\
 & \textbf{TitleBridge} & 78.66 & 88.62 & 92.68 & 96.24 & 78.05 & 88.61 & 91.87 & 96.23 & 4 \\
 & F20 & 73.58 & 86.18 & 85.98 & 92.68 & 72.97 & 86.51 & 85.37 & 92.78 & 3 \\
\bottomrule
\end{tabular*}
\end{table*}
\subsection{Why expansion alone leaves top-ten hits unchanged}
Newly retrieved pages are still scored against the original query, which missed them in the first place. On MuSiQue, the median addition enters the merged ranking at rank 97, and only 27 of 16,204 additions land at rank 29 or better, the cutoff for reaching the top ten under Eq.~\eqref{eq:key}. Expansion without tail slots (N0) therefore produces zero full-hit gains over A0 on both MuSiQue and H-held despite raising pool coverage.

Adding the two tail slots turns those additions into top-ten hits: at $\lambda=20$, expansion raises MuSiQue FH@10 by 4.99 percentage points when tail slots are active versus zero without them, with a similarly positive interaction on both HotpotQA splits (Table~\ref{tab:secondary}). Tail slots applied to the unexpanded pool (A1) change MuSiQue FH@10 by $+0.80$ points ($[-0.04,+1.81]$).

Pushing $\lambda$ higher can match TitleBridge's hit rate without reserved slots, but it disrupts higher-ranked evidence. On the HotpotQA exploration set, raising $\lambda$ to 100 brings N0 to 91.20\% FH@10 (close to TitleBridge's 91.10\%) while knocking a supporting page from ranks 4 through 8 out of the top ten on 16 questions, versus 4 for TitleBridge. By contrast, tie-breaking among tail candidates has a minor effect: sorting by residual IDF coverage instead of merged rank added only one full hit on the exploration split.

\subsection{Supporting evidence coverage}
Page-level gains carry over to the supporting text itself (Table~\ref{tab:evidence}). On MuSiQue, complete supporting-paragraph coverage rises from 17.22\% to 23.15\%, nearly matching the $+5.80$ point document gain, and on H-held the gain in full supporting-sentence coverage equals the document gain.

Still, retrieving every supporting title does not guarantee retrieving every supporting paragraph: of the 809 MuSiQue questions where TitleBridge finds all supporting titles, 262 miss at least one supporting paragraph. On two-hop questions, whenever a retrieved gold page contains multiple paragraphs, the chosen representative is the wrong paragraph in 255 of 632 cases (about 40\%). Another 62 longer questions require two distinct paragraphs from the same page, which a single-chunk-per-title rule cannot satisfy.

\subsection{Behavior at the top five}
Because tail-slot admission leaves ranks 1 through 8 intact, a reader taking only five passages sees none of its replacements. Expansion alone places just 13 of 16,204 added pages into the top five on MuSiQue, so A0 and N1 tie at 22.22\% document All@5 and 13.42\% paragraph All@5.

\section{Specificity of the title signal}
\begin{table*}[t]
\caption{Document FH@10 (\%) of each comparator, with TitleBridge minus comparator ($\Delta$, in pp) and paired 95\% bootstrap intervals over MuSiQue groups or HotpotQA questions. Gains/losses count queries; Permuted averages five shuffles. The bottom three blocks partition MuSiQue.}
\label{tab:control}
\centering\footnotesize
\begin{tabular*}{0.94\textwidth}{@{\extracolsep{\fill}}llrrrr@{}}
\toprule
Set & Comparator & FH@10 & $\Delta$ & Gains/losses & 95\% CI\\
\midrule
H-dev & Permuted & 78.24 & $+13.10$ & --- & $[+11.79,+14.42]$ \\
 & F20 & 87.04 & $+4.31$ & 164/62 & $[+3.08,+5.57]$ \\
 & T10-2 & 84.47 & $+6.88$ & 198/35 & $[+5.66,+8.10]$ \\
\midrule
H-held & Permuted & 75.89 & $+16.79$ & --- & $[+13.70,+19.96]$ \\
 & F20 & 85.98 & $+6.71$ & 42/9 & $[+4.06,+9.55]$ \\
 & T10-2 & 82.52 & $+10.16$ & 53/3 & $[+7.32,+13.01]$ \\
\midrule
MuSiQue & Permuted & 24.11 & $+10.12$ & --- & $[+7.92,+12.69]$ \\
 & F20 & 32.54 & $+1.69$ & 195/155 & $[-0.95,+4.40]$ \\
 & T10-2 & 29.92 & $+4.32$ & 198/96 & $[+1.82,+6.95]$ \\
 & Walk-30 & 32.80 & $+1.44$ & 254/220 & $[-1.36,+4.25]$ \\
\midrule
2 hops & F20 & 46.96 & $+6.26$ & 164/89 & $[+2.81,+9.77]$ \\
 & Walk-30 & 54.13 & $-0.92$ & 166/177 & $[-4.96,+3.20]$ \\
\midrule
3 hops & F20 & 24.37 & $-3.29$ & 31/56 & $[-9.09,+2.01]$ \\
 & Walk-30 & 15.02 & $+6.06$ & 80/34 & $[-1.05,+12.76]$ \\
\midrule
4 hops & F20 & 5.19 & $-2.47$ & 0/10 & $[-5.37,-0.25]$ \\
 & Walk-30 & 2.96 & $-0.25$ & 8/9 & $[-3.98,+4.38]$ \\
\bottomrule
\end{tabular*}
\end{table*}

\subsection{Permuting title assignments}
To verify that downstream promotion depends on real title links rather than arbitrary slot replacement, we hold each query's expanded pool and passage text fixed, randomly permute titles across candidates (including seeds), and rerun reranking and tail-slot selection. Across five permutations, FH@10 falls below Hybrid on all three datasets (Table~\ref{tab:control}). Since shuffling occurs after expansion, this check specifically confirms that the reranker and tail-slot selector rely on accurate title assignments.

\subsection{Second search with body terms}
To compare against text-only expansion from the same three seeds, we extract top-IDF body terms absent from the question and run a second BM25 query, using titles solely as document IDs. Out of two term budgets and three fusion schemes tested on the HotpotQA exploration split, the strongest variant (F20) appends 20 terms and merges rankings via reciprocal rank fusion~\cite{rrf} with the top three seeds fixed. We also include T10-2, which adds ten terms and fills up to two tail slots in the same positions as TitleBridge.

On full MuSiQue, TitleBridge sits 1.69 percentage points above F20 in document FH@10, with a grouped 95\% interval of $[-0.95,+4.40]$ that crosses zero (Table~\ref{tab:control}). TitleBridge beats F20 by 2.71 points in supporting-paragraph FH@10 ($[+0.63,+4.93]$) and beats the tail-slot lexical baseline T10-2 by 4.32 points in document FH@10.

Breaking MuSiQue down by hop count shows why the aggregate numbers are close. TitleBridge outperforms F20 on both HotpotQA splits ($+4.31$ and $+6.71$ points) and by 6.26 points on two-hop MuSiQue questions, whereas F20 edges ahead on three-hop questions ($-3.29$ points) and leads by 2.47 points at four hops (spanning 30 subquestion groups). Because F20 can place expanded documents into ranks 4 and 5, its overall All@5 is also slightly higher (Table~\ref{tab:evidence}).

\subsection{Title-anchored entity graph walk}
We adapt Azad's entity-graph walk~\cite{azad,package} to all 108,251 MuSiQue chunks starting from the same three Hybrid seeds. Walk-30 runs personalized PageRank over a chunk-entity graph seeded by those passages and question entities, placing extra weight on edges linking entities to matching page titles. Unlike TitleBridge, it can reorder the seeds and pick a different representative chunk per page. Dropping the title-anchor weight (Walk-0) lowers document FH@10 from 32.80\% to 30.51\%.

At ten results, TitleBridge and Walk-30 perform similarly overall (34.24\% vs.\ 32.80\% document FH@10, $+1.44$ points, $[-1.36,+4.25]$; 23.15\% vs.\ 23.61\% for paragraphs), though their hits only partially overlap: TitleBridge alone solves 254 questions and Walk-30 alone solves 220. At three hops, Walk-30 scores 15.02\% versus 21.08\% for TitleBridge ($+6.06$ points, $[-1.05,+12.76]$).

At five results, Walk-30 pulls ahead on two-hop questions and supporting paragraphs. Because the walk can promote newly reached pages directly into ranks 1 through 5 and re-select chunks per page, it achieves 44.62\% two-hop document All@5 versus 34.61\% for TitleBridge ($-10.01$ points, $[-14.72,-5.41]$) and leads overall paragraph All@5 by 5.67 points (19.09\% vs.\ 13.42\%, $[-8.16,-3.41]$), while overall document All@5 differs by $-2.92$ points ($[-6.54,+0.60]$).

\section{Scope and boundaries}
\begin{figure}[t]
\centering
\includegraphics[width=\columnwidth]{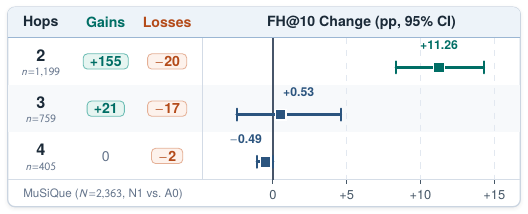}
\caption{MuSiQue document FH@10 for N1 relative to A0. Counts show questions that change outcome. Squares show paired differences with 95\% group intervals (four-hop spans 30 groups).}
\label{fig:hops}
\end{figure}
\subsection{Single-step limits across hop counts}
Of the 137 net gains over A0 on MuSiQue, 135 come from two-hop questions (Fig.~\ref{fig:hops}), raising two-hop document FH@10 from 39.95\% (Hybrid) and 41.95\% (A0) to 53.21\%.

Single-step lookup does not extend to longer chains. At three hops, 21 gains and 17 losses nearly cancel ($+0.53$ points), and at four hops TitleBridge gains zero full hits and loses two ($-0.49$ points), leaving only 16.54\% of four-hop questions with a complete candidate pool even after expansion.

\begin{table}[t]
\caption{Single-hop regressions and title-boundary diagnostics. The upper panel reports title-link frequency and nDCG@10 change from Hybrid (95\% intervals); the lower panel summarizes hidden-title and weak-title checks.}
\label{tab:guard}
\centering\footnotesize
\setlength{\tabcolsep}{2pt}
\begin{tabular*}{\columnwidth}{@{\extracolsep{\fill}}lrrrrr@{}}
\toprule
Corpus & $n$ & Match & Hybrid & $\Delta$ & Interval\\
\midrule
SciFact & 300 & 11.00\% & 0.7301 & $-0.0008$ & $[-0.0023,0.0000]$ \\
NFCorpus & 323 & 1.86\% & 0.3753 & $+0.0007$ & $[0.0000,0.0017]$ \\
FiQA & 648 & 0.00\% & 0.4333 & $0.0000$ & $[0.0000,0.0000]$ \\
\midrule
\multicolumn{6}{@{}l}{Hidden titles, HotpotQA exploration ($n=2{,}000$)}\\
\multicolumn{6}{@{}l}{\quad Expansion gain in FH@10 (pp) \hspace{4pt} $+0.70\;[-0.20,+1.60]$}\\
\multicolumn{6}{@{}l}{Weak titles, sequential dependencies confirmed}\\
\multicolumn{6}{@{}l}{\quad News 0/50 \qquad Articles 0/50 \qquad Filings 0/50}\\
\bottomrule
\end{tabular*}
\end{table}
\subsection{Single-hop retrieval}
To check for single-hop regressions, we run TitleBridge on three BEIR benchmarks~\cite{beir} using document IDs as identifiers, title plus text for initial retrieval, and body text for mention matching. On SciFact and NFCorpus, nDCG@10 shifts by $-0.0008$ and $+0.0007$ relative to Hybrid (Table~\ref{tab:guard}), with title links firing on 11.00\% and 1.86\% of queries, respectively. All 57,638 FiQA documents have empty titles, so FiQA passes through untouched.

\subsection{Weak or hidden titles}
TitleBridge depends on canonical page titles. When we hid HotpotQA titles on the exploration split and inferred page subjects from body spans paired with a body-entity reranker, the best heuristic recovered 23.61\% of normalized titles (ignoring leading articles and parenthetical suffixes) but proposed a median of 45 out-of-pool pages per query before capping, compared with 3 for real titles. With that level of noise, inferred-subject expansion changed FH@10 by $+0.70$ points ($[-0.20,+1.60]$) over in-pool tail-slot placement (Table~\ref{tab:guard}).

We also inspected 50 questions each from MultiHop-RAG news~\cite{news}, DocHop-QA scientific articles~\cite{papers}, and FinMultiHopQA filings~\cite{finance} using two independent LLM annotators to see whether locating a second document required an entity clue from the first. None of the sampled questions showed that sequential bridge dependency, usually because the query already named the target entities. TitleBridge is therefore suited to canonically titled knowledge bases rather than untitled or weakly titled corpora.

\section{Latency and limitations}
\begin{table}[t]
\caption{Single-query latencies in ms. Post-processing starts after Hybrid. Total starts at question encoding and ends at the ten representatives. H-held has 492 questions and MuSiQue has 2,417 here.}
\label{tab:time}
\centering\footnotesize
\setlength{\tabcolsep}{2pt}
\begin{tabular*}{\columnwidth}{@{\extracolsep{\fill}}llrrrr@{}}
\toprule
&&\multicolumn{2}{c}{Post-processing}&\multicolumn{2}{c}{Total}\\
\cmidrule(lr){3-4}\cmidrule(lr){5-6}
Set & Method & P50 & P95 & P50 & P95\\
\midrule
MuSiQue & Hybrid & --- & --- & 37.67 & 42.00 \\
 & N1 & 2.63 & 3.76 & 40.27 & 44.71 \\
 & F20 & 13.68 & 14.68 & 51.23 & 55.93 \\
 & T10-2 & 13.30 & 14.30 & 50.85 & 55.62 \\
 & Walk-30 & 134.14 & 140.19 & 171.61 & 183.40 \\
\midrule
H-held & Hybrid & --- & --- & 27.63 & 28.33 \\
 & N1 & 1.84 & 2.50 & 29.45 & 30.48 \\
 & F20 & 9.11 & 9.79 & 36.74 & 38.18 \\
 & T10-2 & 8.87 & 9.58 & 36.47 & 37.90 \\
\bottomrule
\end{tabular*}
\end{table}
On MuSiQue, nearly all of TitleBridge's runtime comes from the shared hybrid retriever (Table~\ref{tab:time}). Measured one query at a time on the same AMD Instinct MI210 and EPYC 9354 host, median post-processing takes 2.63\,ms for TitleBridge, 13.68\,ms for lexical expansion (F20), and 134.14\,ms for the entity-graph walk (Walk-30). Offline, TitleBridge needs only a title lookup table and document-frequency counts, while the walk requires corpus-wide entity extraction followed at query time by entity recognition, PageRank propagation, and chunk aggregation.

We evaluate retrieval coverage rather than end-to-end reader QA accuracy, and do not compare against second-pass dense encoders or cross-encoder rerankers; the adapted graph walk is evaluated only on MuSiQue. All multi-hop collections are pooled English Wikipedia benchmarks rather than full Wikipedia, where larger title inventories and different distractor distributions can change exact-match precision.

\section{Conclusion}
Exact title lookup over the top three hybrid results recovers supporting pages that initial retrieval misses, and reserving the last two output positions brings those low-ranked additions into the top ten without disturbing earlier ranks. On two-hop MuSiQue questions, this raises complete document coverage from 39.95\% to 53.21\% with 2.63\,ms of median post-processing. The method does not extend to three- or four-hop chains, and when only five results are returned, a title-anchored entity walk retrieves more complete two-hop sets at higher latency. Even when TitleBridge finds every supporting page, paragraph-level misses remain common (262 of 809 full-title MuSiQue queries); choosing the right passage within a retrieved page is the main remaining bottleneck.
\appendix[Robustness of the comparisons]
Table~\ref{tab:secondary} lists paired 95\% bootstrap intervals for secondary contrasts. Across all three datasets, the positive interaction term $(\mathrm{N1}-\mathrm{A1})-(\mathrm{N0}-\mathrm{A0})$ confirms that title expansion pays off specifically when paired with tail-slot admission.

Two details of MuSiQue affect these numbers. Including the 54 single-title development questions shifts the $\mathrm{N1}-\mathrm{A0}$ gain slightly from 5.80 to 5.67 percentage points, since both systems solve 53 of those 54 queries. At four hops, heavy subquestion reuse leaves only 30 independent groups, with the largest group holding nearly one-eighth of the subset; dropping any single group preserves the negative sign of $\mathrm{N1}-\mathrm{A0}$ ($-0.49$ points).

Clustering MuSiQue questions by shared subquestions produces wider intervals than naive question-level resampling. Several secondary contrasts whose ungrouped intervals exclude zero cross zero under grouped resampling: overall document FH@10 for $\mathrm{N1}-\mathrm{F20}$ and $\mathrm{A1}-\mathrm{A0}$, overall document All@5 for N1 against F20 and Walk-30, three-hop document FH@10 among TitleBridge, F20, Walk-30, and Hybrid, and three-hop macro recall@10 for $\mathrm{A0}-\mathrm{Hybrid}$.

\begin{table}[!ht]
\caption{Secondary paired differences (pp) with 95\% bootstrap intervals over MuSiQue groups or HotpotQA questions. Interaction is $(\mathrm{N1}-\mathrm{A1})-(\mathrm{N0}-\mathrm{A0})$.}
\label{tab:secondary}
\centering\footnotesize
\setlength{\tabcolsep}{2pt}
\begin{tabular*}{\columnwidth}{@{\extracolsep{\fill}}llrr@{}}
\toprule
Set & Contrast & Change & 95\% CI\\
\midrule
\multicolumn{4}{l}{Document FH@10}\\
MuSiQue & N1 $-$ Hybrid & $+7.11$ & $[+4.91,+9.73]$ \\
2 hops & N1 $-$ Hybrid & $+13.26$ & $[+9.89,+16.70]$ \\
MuSiQue & N1 $-$ E1 & $+4.99$ & $[+3.42,+6.79]$ \\
MuSiQue & N1 $-$ L1 & $+4.78$ & $[+3.27,+6.54]$ \\
MuSiQue & A1 $-$ A0 & $+0.80$ & $[-0.04,+1.81]$ \\
MuSiQue & Walk-30 $-$ Walk-0 & $+2.29$ & $[+0.60,+4.52]$ \\
MuSiQue & Interaction & $+4.99$ & $[+3.42,+6.79]$ \\
H-dev & Interaction & $+3.08$ & $[+2.24,+4.01]$ \\
H-held & Interaction & $+2.64$ & $[+0.41,+4.88]$ \\
\midrule
\multicolumn{4}{l}{Supporting paragraph or sentence FH@10}\\
MuSiQue & N1 $-$ A0 & $+5.92$ & $[+4.12,+8.08]$ \\
2 hops & N1 $-$ A0 & $+11.01$ & $[+8.18,+13.98]$ \\
MuSiQue & N1 $-$ F20 & $+2.71$ & $[+0.63,+4.93]$ \\
MuSiQue & N1 $-$ Walk-30 & $-0.47$ & $[-2.56,+1.50]$ \\
H-dev & N1 $-$ A0 & $+4.81$ & $[+3.76,+5.91]$ \\
H-held & N1 $-$ A0 & $+6.30$ & $[+3.86,+8.94]$ \\
\midrule
\multicolumn{4}{l}{Document All@5}\\
MuSiQue & N1 $-$ Walk-30 & $-2.92$ & $[-6.54,+0.60]$ \\
2 hops & N1 $-$ Walk-30 & $-10.01$ & $[-14.72,-5.41]$ \\
\midrule
\multicolumn{4}{l}{Document macro recall at ten}\\
3 hops & A0 $-$ Hybrid & $-0.66$ & $[-1.84,+0.31]$ \\
\bottomrule
\end{tabular*}
\end{table}
\IEEEtriggeratref{9}

\end{document}